\documentclass[sigconf,natbib=false]{acmart}
\AtBeginDocument{%
  }

\setcopyright{none}
\acmConference{}{}{}
\renewcommand\footnotetextcopyrightpermission[1]{}

\RequirePackage[
  datamodel=acmdatamodel,
  style=acmnumeric,
  ]{biblatex}
\AtEveryBibitem{\clearlist{language}}
\AtEveryBibitem{\clearfield{month}}
\AtEveryCitekey{\clearfield{month}}

\usepackage{booktabs,tabularx}

\begin{document}

\title{How Programmers Express Emotions About Coding Agents: An Exploratory Analysis of Comments on Critical YouTube Videos}
\renewcommand{\shorttitle}{How Programmers Express Emotions About Coding Agents}


\author{Ville Heilala}
\orcid{0000-0003-2068-2777}
\affiliation{%
  \institution{University of Jyväskylä}
  \city{Jyväskylä}
  \country{Finland}
}
\email{ville.s.heilala@jyu.fi}

\author{Pauliina Rikala}
\orcid{0000-0002-3736-8402}
\affiliation{%
  \institution{University of Jyväskylä}
  \city{Jyväskylä}
  \country{Finland}
}
\email{pauliina.p.rikala@jyu.fi}

\author{Sami Lehesvuori}
\orcid{0000-0003-3889-5279}
\affiliation{%
  \institution{University of Jyväskylä}
  \city{Jyväskylä}
  \country{Finland}
}
\email{sami.lehesvuori@jyu.fi}

\author{Danial Hooshyar}
\orcid{0000-0002-9143-6648}
\affiliation{%
  \institution{University of Jyväskylä}
  \city{Jyväskylä}
  \country{Finland}
}
\email{danial.d.hooshyar@jyu.fi}

\author{Raija Hämäläinen}
\orcid{0000-0002-3248-9619}
\affiliation{%
  \institution{University of Jyväskylä}
  \city{Jyväskylä}
  \country{Finland}
}
\email{raija.h.hamalainen@jyu.fi}

\renewcommand{\shortauthors}{V. Heilala et al.}

\begin{abstract}
Coding agents shift programming from writing code to directing and verifying AI output, changing what programming learners need to master. We analyzed 38,938 comments on 20 YouTube videos critically discussing agentic coding. We compared two transformer emotion classifiers with different label schemes, clustered their outputs into emotion profiles, and characterized the profiles with psycholinguistic features. Most representative comments took evaluative stances on agentic coding rather than expressing emotion. Where emotional tone was found, it centered on two appraisals central to control-value theory: control over one's work and the value of programming. Agents could restore or erode the enjoyment of programming depending on where representative commenters located its value. Other expressions concerned losses already experienced and risks to software and society in addition to representative commenters' own careers. For artificial intelligence in education (AIED), the findings call for validating text-based affect detection across multiple tools and content, explicitly teaching students how to delegate well-specified tasks to agents and verify their output, and designing agents that foster learners' reasoning.
\end{abstract}



\maketitle

\section{Introduction}

Software development is one of the most common application areas of agentic AI \cite{oecd2026agentic}. Coding agents plan and implement multi-step changes across a codebase with little human guidance, and soon after their release, they were used in an estimated over a quarter of active GitHub projects \cite{robbes_agentic_2026}. As a result, programming work is shifting from writing code to directing, evaluating, and correcting AI output \cite{bird_taking_2022,chen_code_2026,sergeyuk_human-ai_2026,vella_impact_2026}, creating new skill requirements \cite{rikala2024skillgaps}. Comprehending and verifying code one did not write becomes a core skill, yet novices often struggle with it even with GenAI support \cite{qiao_systematic_2026}. For AIED and computing education, the shift sharpens a known tension: AI assistance raises task performance but not knowledge gains or transfer \cite{alanazi_influence_2025,bassner_less_2026,kumar_generative_2026} and can foster metacognitive laziness \cite{fan_beware_2025} and unrealistic beliefs of competence \cite{prather_widening_2024}.

Less is known about the affective side of this shift, although emotions shape learners' engagement, strategy use, and achievement \cite{pekrun_control-value_2006}, and learning to program is intensive and emotionally demanding \cite{bosch_affective_2017,coto_emotions_2022,zhidkikh_reproducing_2024}. AI assistance can reduce frustration and anxiety in the moment \cite{bassner_less_2026,fan_impact_2025}. However, the added demands of AI-assisted work have been linked to technology-related stress and distress \cite{rikala2026technostress}, and computing students report AI-related anxiety and career uncertainty \cite{baek_chatgpt_2024,al-nasah_artificial_2026}. Three gaps remain. First, research on AI in computing education has focused on code-completion and conversational assistants rather than autonomous coding agents \cite{nathaniel_literature_2025,farooq_ai_2026,kumar_generative_2026}, and on cognitive rather than emotional harms \cite{bernstein_beyond_2025}. Second, affective experience has mostly been measured through self-reports in surveys and short interventions \cite{farooq_ai_2026,kumar_generative_2026}. Third, analyses of online AI discourse have measured polarity \cite[e.g.,][]{adeshola_opportunities_2024} and seldom discrete emotions \cite{zhu_sentiments_2025}, although sentiment tools often disagree \cite{jung_engineers_2022}. YouTube comment sections, a major space for informal learning and critique \cite{lange_informal_2018,dubovi_empirical_2020}, offer a novel view: programmers responding to agentic coding unprompted and in their own words.

This study provides an initial mapping of the emotions expressed in critical YouTube discourse on agentic coding. We examine comments on 20 YouTube videos that critically discuss agentic coding. We compare two emotion classifiers trained on different label schemes, identify emotion profiles by clustering their outputs, and characterize the psycholinguistic profiles using an independent dictionary-based method. We ask which emotions are expressed and how consistently the classifiers identify them (RQ1), and how the resulting emotion profiles differ in affect, self-focus, and time orientation (RQ2). The study contributes an exploratory account of these emotions, methodological evidence on detecting affect from text, and implications for AIED, specifically for programming education with coding agents.

\section{Background}

\subsection{From coding assistants to coding agents}
\label{section2_1}

One of the first commercial transformer-based programming assistants, GitHub Copilot, was released on June 29, 2021\footnote{https://web.archive.org/web/20210629182059/https://github.blog/2021-06-29-introducing-github-copilot-ai-pair-programmer/}. On March 12, 2024, Cognition Labs introduced Devin, ``the first AI software engineer''\footnote{https://web.archive.org/web/20240327121352/https://www.cognition-labs.com/introducing-devin}, and AI assistance has since evolved into autonomous coding agents, now adopted, for example, by many active GitHub projects \cite{robbes_agentic_2026}. We define AI-assisted programming along two continua. The first is human verification, which runs from vibe coding, a term coined in 2025 for giving ``in to the vibes'' \cite{karpathy2025vibe} of creating with AI-generated code without aiming to fully comprehend it, which in practice often means using code one does not understand and skipping testing \cite{fawzy_vibe_2026}, to reviewed, engineering-grade practice in which developers verify and take responsibility for generated code \cite{kudriavtseva_my_2025,sergeyuk_human-ai_2026,kumar_why_2025}. The second is tool autonomy, which runs from inline completion \cite{bird_taking_2022} through chat-based copilots \cite{tang_programming_2026} to agentic coding, in which agents decompose natural-language goals, write and execute code, and submit changes with minimal human intervention \cite{robbes_agentic_2026,agarwal_ai_2026,chen_code_2026}.

Even with early code-completion assistants, developers spent more time reviewing suggested code than writing it, and this was expected to move developer work further toward assessing AI output \cite{bird_taking_2022}. With coding agents, this shift has become the defining feature of the work: developers report spending less time writing code and more time directing, evaluating, and correcting AI output, which is termed ``supervisory engineering work'' \cite{vella_impact_2026}. Even in chat-based work with IDE-integrated assistants, developers delegate diagnosis, comprehension, and validation to the AI rather than engaging with the code directly \cite{tang_programming_2026}. Agents reduce the effort needed to complete tasks, yet developers struggle to understand what the agent has done \cite{chen_code_2026}, and incremental collaboration with agents may work better than delegating whole tasks at once \cite{kumar_why_2025}.

Research on AI coding in computing education has so far focused on code-completion and conversational assistants. Recent reviews covering studies published up to February 2024 \cite{nathaniel_literature_2025}, December 2024 \cite{guizani_at_2026}, February 2025 \cite{farooq_ai_2026}, and April 2026 \cite{kumar_generative_2026} identify ChatGPT and GitHub Copilot as the most studied tools, and none identify autonomous coding agents. Related studies documented, for example, cognitive and metacognitive difficulties among novices using Copilot \cite{prather_its_2024}, faster task completion accompanied by students' concern that they did not understand the generated code \cite{shihab_effects_2025}, and, across the literature, efficiency gains that do not transfer to independent skill \cite{kumar_generative_2026}. Affect has been examined mainly as a predictor of how students use AI, for example, fear of failure being associated with higher and earlier AI use \cite{margulieux_self-regulation_2024}, rather than as an outcome. If emotion was examined directly, AI assistance did not significantly change novice programmers' emotions or self-efficacy \cite[e.g.,][]{gardella_performance_2024}. Evidence on agentic tools is just beginning to emerge: students who delegate execution to AI rather than seek explanations perform worse \cite{rinja_unpacking_2027}, and coding agents may speed up task completion while weakening students' comprehension of their own code \cite{balepur_impaired_2026}. The reviews also identify small samples, short single-course interventions, and reliance on self-reported data as recurring limitations \cite{farooq_ai_2026,kumar_generative_2026}. How programmers respond emotionally to agentic coding, as they express it unprompted in their own words, remains largely unexamined.

\subsection{Cognitive and affective side effects}

The shift from writing to supervising code (Section \ref{section2_1}) creates a tension: verifying an agent's output requires the understanding that delegation tends to erode. In programming education, AI assistance reliably raises task performance but not learning. A meta-analysis of 35 controlled studies found faster completion and higher scores, but no significant advantage in learning success \cite{alanazi_influence_2025}, and in a randomized trial with 275 introductory programming students, neither unrestricted ChatGPT nor a scaffolded AI tutor improved knowledge gains or code comprehension despite higher exercise scores \cite{bassner_less_2026}. Gains achieved with AI as a problem solver did not transfer to next tasks completed without it \cite{chakraborty_effect_2026}, and struggling novices could finish with a false impression of competence \cite{prather_widening_2024,tuhkala_interconnection_2024}. Professional developers also delegate diagnosis, comprehension, and validation to IDE assistants without directly observing the code \cite{tang_programming_2026} and perceive their own secure-coding proficiency as declining \cite{kudriavtseva_my_2025}. In general, with coding agents, users struggle to understand what the agent has done \cite{chen_code_2026}. More broadly, knowledge workers who place more confidence in AI report engaging in less critical thinking \cite{lee_impact_2025}. These studies measure what programmers can do, and they say less about how programmers experience the change.

In the moment, AI assistance tends to ease negative emotions: students using AI reported less frustration \cite{bassner_less_2026}, less programming anxiety \cite{fan_impact_2025}, and continued use led professional developers to find coding assistants more enjoyable and useful \cite{butler_dear_2025}. However, these tools also introduce new demands, including cognitive load from interacting with the AI \cite{brandebusemeyer_developers_2026} and emotional stress and blurred work–life boundaries \cite{meem_investigating_2025,guizani_at_2026}. More autonomous assistance raises questions of control, code understanding, and ownership \cite{pu_assistance_2025}, and developers report frustration in deciding how much autonomy to grant coding agents \cite{shukla_hedwig_2026}. In online discourse, software engineers express positive and negative affect toward AI at the same time, including excitement alongside fear and sadness \cite{altork_motivation_2026}.

A second line of inquiry concerns anticipation rather than experience. Most programmers are not yet worried about being replaced, but they are concerned about the future \cite{kuhail_will_2024}, and students imagining AI-based development expressed loss of control and fear of replacement \cite{melegati_exploring_2024}. Among university students, computer science majors in particular raised concerns about job displacement \cite{baek_chatgpt_2024}, and information technology students reported higher AI anxiety and career uncertainty than engineering students \cite{al-nasah_artificial_2026}. Beyond software, job insecurity emerging from working alongside AI predicts anxiety about learning new technology and lower well-being \cite{wu_buffering_2024,atallah_digital_2026}. Emotions about one's own work and about the profession's future may therefore have different sources and different consequences.

For learners, these emotions matter. In control-value theory, achievement emotions arise from appraisals of control and value and shape engagement, strategy use, and achievement \cite{pekrun_control-value_2006}. Learning to program is emotionally demanding: confusion and frustration are common, and although frustration and boredom predict weaker learning, transitions between confusion and frustration are weakly associated with learning gains \cite{bosch_affective_2017,atiq_qualitative_2022}. AI's relief of frustration is therefore double-edged, consistent with the dissociation between performance and learning described above \cite{bassner_less_2026}. Coding agents plausibly alter both appraisals: delegation can reduce felt control over one's code, and automation can call into question the value of programming skills and careers. Yet emotions in learning to program remain understudied \cite{coto_emotions_2022}, and peer-reviewed studies of students working with coding agents are still scarce. Evidence on AI-related affect comes mostly from surveys, interviews, and lab studies of earlier tools, which is why unprompted online discourse offers a novel view \cite[e.g.,][]{altork_motivation_2026,hasan_learning_2026}

\subsection{Studying emotions in developer discourse}

YouTube is a major venue for informal learning, where viewers learn from videos and also through feedback, critique, and discussion in the comments \cite{lange_informal_2018}. Comment sections can support argumentation and knowledge co-construction beyond information sharing \cite{dubovi_empirical_2020}, and in coding tutorials, they serve as places to seek help, share programming questions, and discuss the tools they learn \cite{zhu_sentiments_2025}. Programmers increasingly use such spaces to discuss AI as well: online discourse has been used to study developers' affective responses to AI \cite{altork_motivation_2026}, novices' emotions on r/learnprogramming on Reddit \cite{hasan_learning_2026}, and vibe coding through YouTube videos \cite{chou_building_2026}. A related study of about 31,000 YouTube comments on learning programming with ChatGPT found mostly positive attitudes, with concerns about incorrect output and debugging \cite{zhu_sentiments_2025}. However, to our knowledge, no study has examined how programmers respond to agentic coding in critical discussions on YouTube.

Quantifying affective features in such text is itself a methodological challenge. Off-the-shelf sentiment tools trained on reviews or general social media misclassify technical language, and the choice of tool can reverse the conclusions of software engineering studies \cite{jongeling_negative_2017,lin_sentiment_2018}. Even tools built for software engineering disagree with one another at a fine-grained level \cite{novielli_assessment_2021}. For example, four commercial tools assigned the same sentiment to less than half of a large set of social media posts, including YouTube comments, with the disagreements explained by psycholinguistic features such as affect and tone \cite{jung_engineers_2022}. Prior YouTube studies of programming learning have mostly relied on a single tool and on polarity  \cite[e.g.,][]{zhu_sentiments_2025}, which cannot distinguish, for example, fear about the future from anger at a tool.

We therefore treat classifier output as something to compare rather than assume. We used two transformer classifiers trained on different label schemes, one predicting Ekman's basic emotions and one predicting 27 fine-grained emotions, both previously applied to software engineering and online discourse \cite{vaccargiu_technical_2026,kumar_what_2024}, and we examine where they agree and diverge. We characterize the resulting emotion profiles with Linguistic Inquiry and Word Count (LIWC-22; \cite{boyd2022}), an independent dictionary-based method that also captures dimensions the classifiers do not, such as self-focus, time orientation, and cognitive processing. We ask:

\begin{itemize}
    \item[RQ1:] What emotions are expressed in critical YouTube discourse on agentic coding, and how consistently do two emotion classifiers trained on different label schemes identify them?
    \item[RQ2:] What emotion profiles emerge, and how do they differ in affective language, self-focus, and time orientation?
\end{itemize}

\section{Materials and methods}

\subsection{Data collection}

Videos (n = 20) were selected through purposive sampling \cite[e.g.,][]{mo_beyond_2026}, targeting those that address critical aspects of agentic coding. Initial YouTube searches combined "agentic coding" with terms like ``critical'', ``anxiety'', ``burnout'', ``stress'', and ``hate''. We defined a video as critical if its main purpose was to question or evaluate the limitations, risks, or costs of agentic coding (e.g., for code quality, skills, work, or well-being), rather than to teach or promote its use. The sample was then extended by snowballing \cite[e.g.,][]{lawson_skin_2021}, following related videos and videos referenced by the creators. To be included, a video had to be in English and critically discuss agentic coding. Data were collected from public videos using the YouTube Data API, with access granted through the YouTube Researcher Program. Commenters were informed about the study by publishing a research information notice on the research project website. To prevent commenters from being identified, we paraphrased all quoted comments by condensing the main idea and using synonyms while preserving their original meaning.

\begin{figure}[htbp]
    \centering
    \includegraphics[width=.85\linewidth]{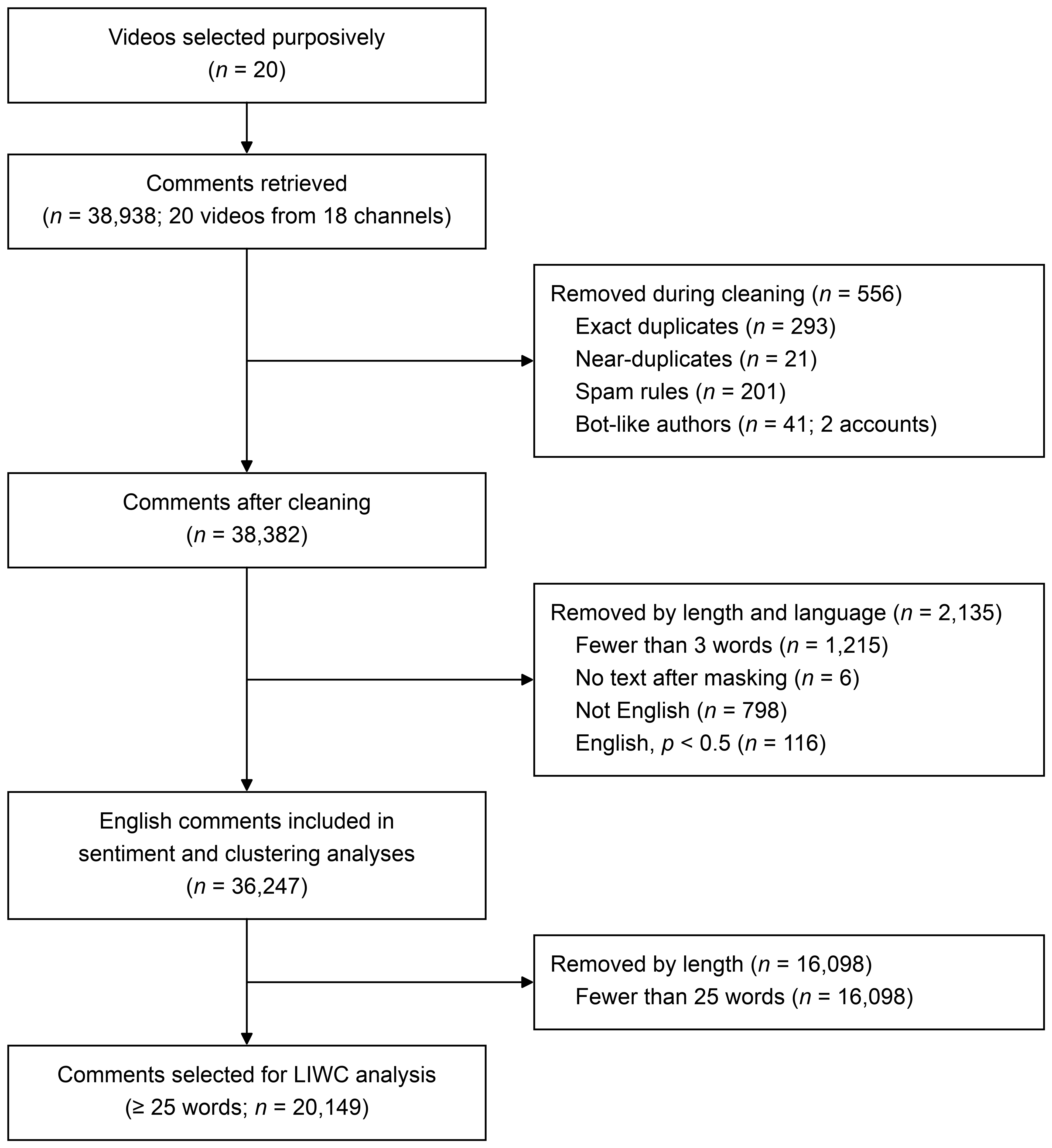}
    \caption{Preprocessing and analysis of the corpus}
    \Description[Preprocessing and analysis of the corpus]{A flow chart describing preprocessing and analysis of the corpus}
    \label{fig:flow}
\end{figure}

The corpus consisted of public comments ($N$ = 38,938) from 20 public YouTube videos published by 18 distinct public channels, all available at the time of retrieval in September 2026. The comments span from September 2025 to September 2026. Together, the videos had accumulated approximately 8.5 million views, with a median of 218,000 views per video, and had 19.5 million subscribers. View, comment, and subscriber counts are those reported by the YouTube Data API at the time of retrieval. The comment counts include replies. Comments were Unicode-normalized and lowercased, then filtered in sequence to remove exact and near-duplicates, rule-based spam, and bot-like authors who repeated near-identical text across videos or posted in rapid bursts. English comments were identified with GlotLID \cite{kargaran_glotlid_2023} after masking URLs, code, numbers, and emoji, keeping comments of 3+ words whose top label was English or an English-based variety with probability $\geq$ 0.5, and comments in which at least 25\% of words were English words (Figure \ref{fig:flow}).

\subsection{Data analysis}

\subsubsection{Emotion classification}

Text-based emotion research commonly uses discrete categories derived from Ekman's basic emotions (anger, disgust, fear, joy, sadness, and surprise), originally proposed as emotions recognized across cultures \cite{ekman_constants_1971,ekman_facial_1992}. We adopt this scheme for three reasons. First, it matches the emotions most often studied in software engineering: a systematic review of 66 studies found anger, fear, disgust, sadness, and joy among the most frequently reported \cite{sanchez-gordon_taking_2019}. Second, when five emotion schemes were compared for annotating social media text, Ekman's scored highest overall \cite{zhang_evaluation_2024}. Third, a compact scheme provides a common set of categories onto which classifiers trained on different label sets can be mapped and compared. Basic-emotion theory is contested, however, especially as a basis for inferring emotion from facial movement \cite[e.g.,][]{barrett_emotional_2019}, and in a small annotation study, adults agreed poorly when labeling emotionally complex everyday texts with Ekman's categories \cite{corbin_comparison_2023}. We therefore treat the classification categories as an analytic coding scheme, not as evidence of emotional experience. Throughout, \textit{affect} is the umbrella term and \textit{emotion} denotes discrete categories. The method captures \textit{expressed emotion} because the classifiers estimate which emotion a reader would perceive in a comment and the dictionary-based method counts affective words, and neither shows what commenters felt. The classifiers were not validated against human annotation of this corpus, so agreement between them indicates consistency, not accuracy.

We classified emotions with two pretrained transformer classifiers that use different label schemes, so we could compare their outputs rather than rely on a single tool. The Emotion English DistilRoBERTa-base classifier\footnote{https://huggingface.co/j-hartmann/emotion-english-distilroberta-base} predicts Ekman's six basic emotions plus neutral, having been trained on a balanced sample from six English emotion datasets (reported accuracy 66\% vs. chance 14\%) \cite{hartmann2022emotionenglish}. The second classifier\footnote{https://huggingface.co/SamLowe/roberta-base-go\_emotions} based on the roberta-base \cite{liu_roberta_2019} model trained on the GoEmotions dataset \cite{demszky_goemotions_2020} predicts 27 emotions plus neutral as independent labels. These emotion categories were mapped onto Ekman's categories using the authors' published grouping, in which, for example, all positive emotions, including approval, admiration, and gratitude, fall under joy \cite{demszky_goemotions_2020}. Both classifiers have been used in analyzing emotional dynamics in software engineering \cite[e.g.,][]{vaccargiu_technical_2026,kumar_what_2024} and YouTube comments data \cite[e.g.,][]{kilaberia_behind_2026}.

\subsubsection{Emotion profiles}

All comments after preprocessing (n = 36,247) were clustered on their emotion probabilities. For each comment, the seven class probabilities of the two classifiers were rescaled to sum to one and averaged, square-root transformed (Hellinger transformation; \cite{legendre_ecologically_2001}), and clustered with K-spatialmedians, a robust k-means variant with spatial-median \cite{hamalainen_comparison_2017,heilala_adapting_2023}. Solutions with k = 2–10 were compared on silhouette \cite{rousseeuw_silhouettes_1987} against column-permuted data, bootstrap stability (adjusted Rand index; \cite{hubert_comparing_1985}), agreement with k-means, and gains in the clustering objective. For the selected solution, per-cluster stability was assessed with bootstrap Jaccard similarity \cite{hennig_cluster-wise_2007}. To interpret the profiles, we qualitatively close-read the 15 most typical comments in each profile (120 in total), those closest to its spatial-median prototype \cite{nelson_computational_2020,gillings_interpretation_2023}.

The resulting emotion profiles were characterized using a psycholinguistic approach. LIWC-22 \cite{boyd2022} is a dictionary-based text analysis program that counts the words of a text belonging to over 100 psychologically validated categories, such as affect, cognitive processes, pronouns, and time orientation, and reports each category as a percentage of the text's words. LIWC has been used, for example, to examine potential AI risks in higher education \cite{pikhart_reporting_2025}, the use of GenAI policies in doctoral counselor education programs \cite{campbell_examining_2025}, and developer-LLM conversations about software issue resolution in GitHub \cite{ehsani_what_2026}. We used LIWC to characterize emotion profiles with an independent, lexicon-based method: to check whether the classifier-based profiles converged with emotion words in the comments (a check of convergence, not a validation of the classifiers) and to describe profiles along dimensions the emotion classifiers do not capture, such as self-focus, time orientation, and cognitive processing. Because LIWC scores are proportions of words and are unstable for very short texts, the analysis was restricted to comments of at least 25 words (n = 20,149).

LIWC category scores are percentages of a comment's words (summary variables: 0--100 composite scores). Because these scores were skewed and many comments scored zero on a category, the emotion profiles were compared with rank-based effect sizes \cite{fiel_peres_effect_2026} rather than differences in means. For each profile and LIWC-22 feature, Cliff's $\delta$ \cite{cliff_dominance_1993} compared the profile's comments with all other comments. Cliff's $\delta$ is the probability that a randomly chosen comment from the profile scores higher on the feature than a randomly chosen other comment, minus the probability that it scores lower; it ranges from $-1$ (every profile comment scores lower) through 0 (no difference) to 1 (every profile comment scores higher), and ties, such as two zero scores, count toward neither. It was computed from the two-sided Mann--Whitney $U$ statistic as $\delta = 2U/(n_1 n_2) - 1$ \cite{fiel_peres_effect_2026}. Because there is no consensus on magnitude thresholds for $\delta$, we followed \cite{fiel_peres_effect_2026} and interpreted $|\delta| \geq .11$, .28, and .43 as small, medium, and large effects.

To summarize how strongly a feature differed across all eight profiles at once, we used the Kruskal--Wallis test and its effect size \cite[e.g.,][]{corbin_comparison_2023,santiago-rosario_teacher_2025}, ordinal eta-squared, $\eta^2_H = (H - k + 1)/(N - k)$, where $H$ is the test statistic, $k$ the number of profiles, and $N$ the number of comments \cite{fiel_peres_effect_2026}. Rather than running all pairwise post-hoc comparisons, we compared each profile with all other comments to characterize each profile, and we base interpretation on effect sizes rather than significance. $\eta^2_H$ ranges from 0 (no association between profile membership and the ranked scores) to 1, and values of .01, .06, and .14 are conventionally read as small, medium, and large \cite{fiel_peres_effect_2026}. $P$-values were corrected for multiple comparisons with the Benjamini--Hochberg procedure \cite{benjamini_controlling_1995}.

\section{Results}

\subsection{Emotions expressed and classifier agreement}

\begin{figure}[htbp]
    \centering
    \includegraphics[width=.75\linewidth]{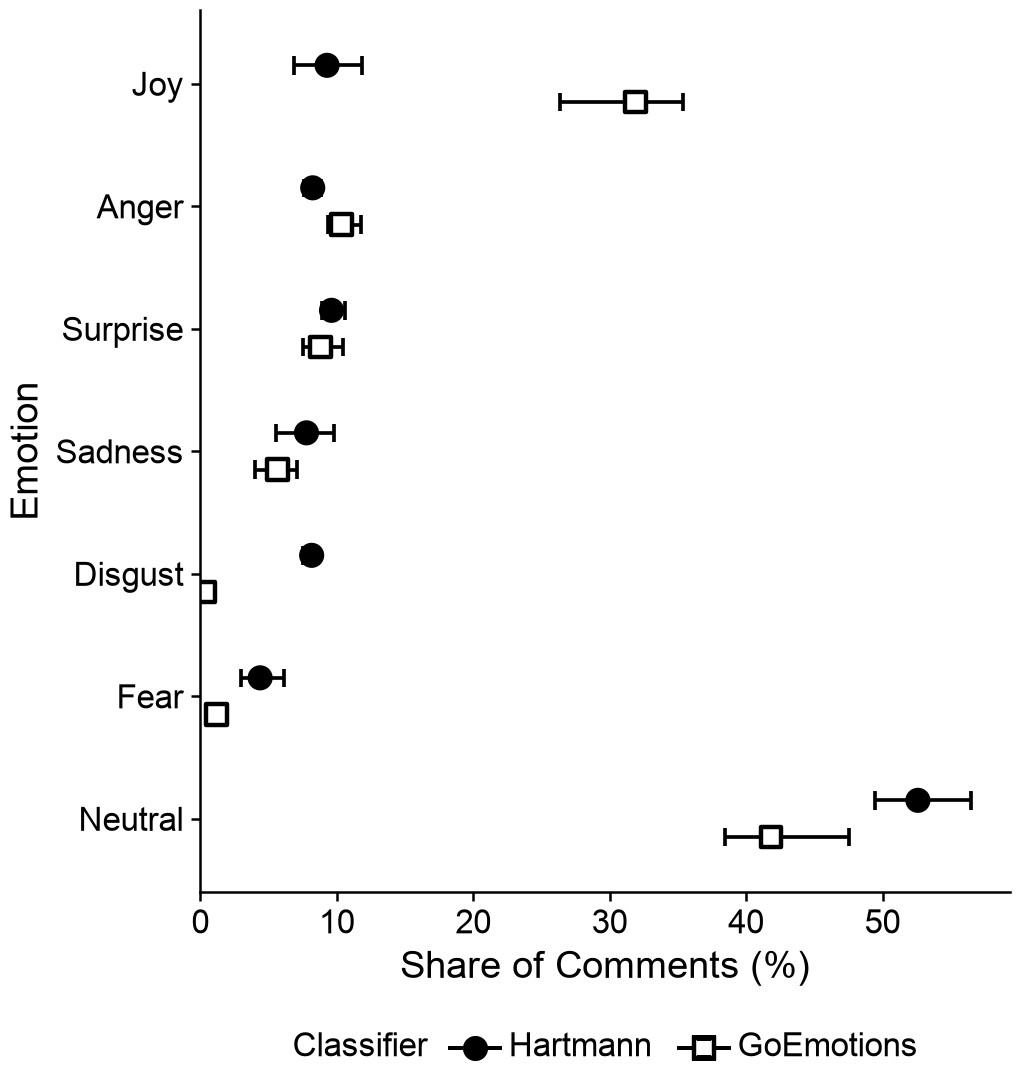}
    \caption{Share of comments ($N$ = 36,247) by emotion and classifier. Error bars show 95\% bootstrap confidence intervals (2,000 resamples of videos).}
    \Description[Share of comments by emotion and classifier]{A plot describing the share of comments by emotion and classifier}
    \label{fig:shares}
\end{figure}

Both classifiers (Figure \ref{fig:shares}) labeled most comments as neutral (DistilRoBERTa: 52.6\%, 95\% CI [49.4, 56.5]; GoEmotions: 41.8\%, [38.4, 47.5]). The DistilRoBERTa classifier assigned similar shares to surprise (9.6\%, [8.9, 10.6]), joy (9.3\%, [6.9, 11.9]), anger (8.2\%, [7.6, 8.8]), disgust (8.2\%, [7.5, 8.6]), and sadness (7.8\%, [5.6, 9.8]), whereas fear was less frequent (4.4\%, [3.0, 6.1]). The classifiers converged on anger (8.2\% vs.\ 10.3\%) and surprise (9.6\% vs.\ 8.8\%) and agreed that fear was rare (4.4\% vs.\ 1.2\%), but diverged on joy and disgust. GoEmotions assigned more than three times as many comments to joy (31.9\%, [26.3, 35.4], vs.\ 9.3\%), reflecting the GoEmotions-to-Ekman mapping, which assigns other positive emotions to joy. Among GoEmotions' fine-grained labels, approval was the most frequent non-neutral label (18.9\% of comments), followed by annoyance (8.8\%), disapproval (8.7\%), and admiration (8.4\%), whereas joy itself was assigned to only 4.0\%. Conversely, GoEmotions rarely assigned disgust (0.3\%, [0.2, 0.4], vs.\ 8.2\%); comments that DistilRoBERTa classified as disgust were labeled neutral (29\%), annoyance (24\%), or disapproval (10\%) by GoEmotions. Overall, the two classifiers assigned the same top label to 46.1\% of comments (Cohen's $\kappa$ = .26, 95\% CI [.24, .30]). Both were also often uncertain: the median top-label probability was .74 for DistilRoBERTa and .65 for GoEmotions, and 18\% and 25\% of comments, respectively, had no label above .5.

\subsection{Emotion profiles}

\begin{figure}[htbp]
    \centering
    \includegraphics[width=.90\linewidth]{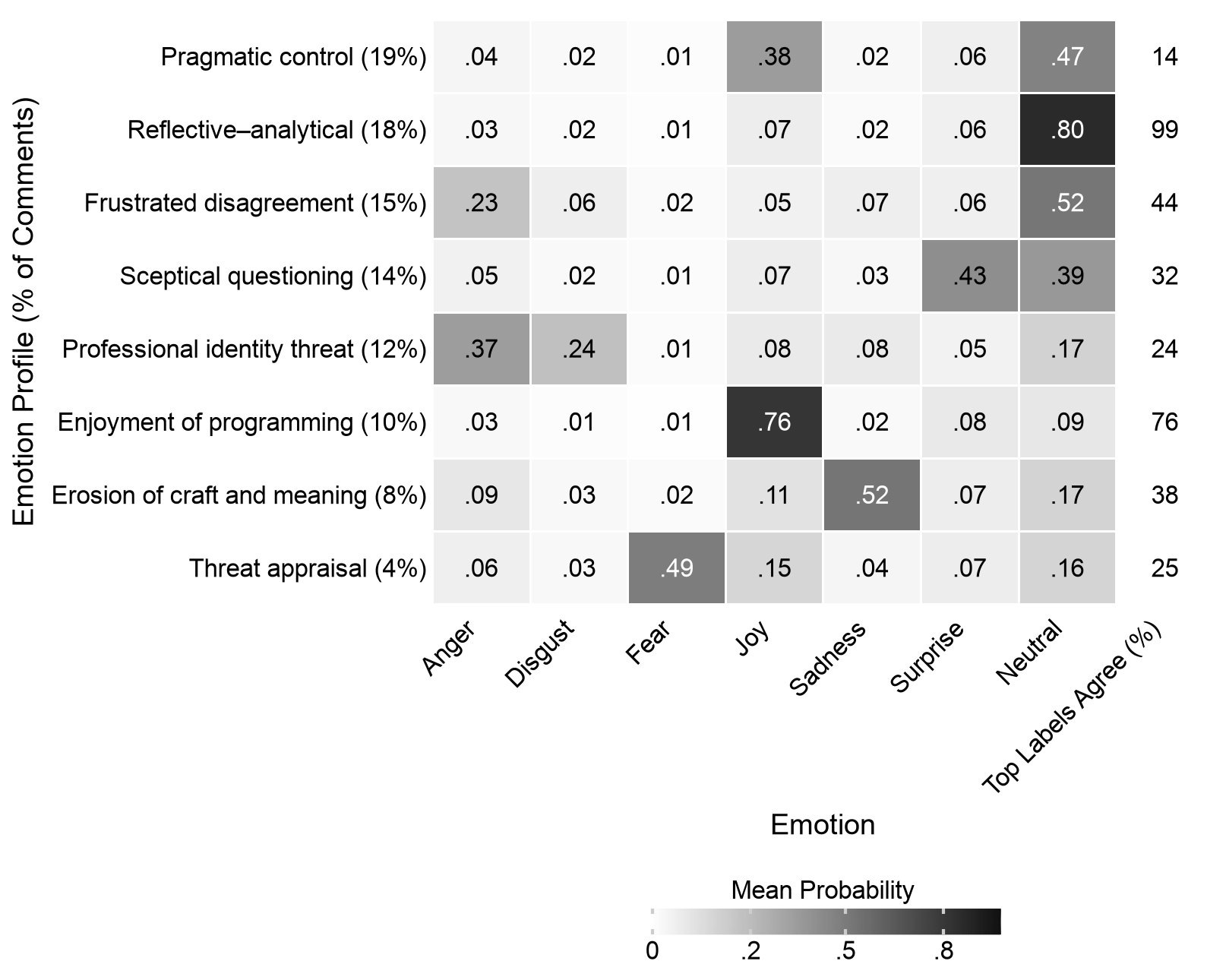}
    \caption{Mean Emotion Probabilities of the Emotion Profiles}
    \Description[Mean Emotion Probabilities of the Emotion Profiles]{A heat map describing mean emotion probabilities of the emotion profiles}
    \label{fig:cluster-profiles}
\end{figure}

\begin{table*}[htbp]
\centering
\small
\caption{LIWC-22 Characteristics of the Emotion Profiles (Cliff's $\delta$, Profile vs All Other Comments)}
\label{tab:liwc-profiles}
\setlength{\tabcolsep}{4pt}
\begin{tabular}{lrrrrrrrrr}
\toprule
Feature & \shortstack{Pragmatic\\control} & \shortstack{Reflective--\\analytical} & \shortstack{Frustrated\\disagreement} & \shortstack{Skeptical\\questioning} & \shortstack{Professional\\identity threat} & \shortstack{Enjoyment of\\programming} & \shortstack{Erosion of craft\\and meaning} & \shortstack{Threat\\appraisal} & $\eta^2_H$ \\
\midrule
\textit{Affect} &  &  &  &  &  &  &  &  &  \\
\quad Emotional tone & \textbf{.34} & $-$.01$^\dagger$ & $-$.17 & .00$^\dagger$ & \textbf{$-$.37} & \textbf{.56} & $-$.15 & \textbf{$-$.32} & .178 \\
\quad Positive tone & .26 & $-$.24 & $-$.18 & $-$.16 & $-$.10 & \textbf{.57} & .07 & $-$.04 & .133 \\
\quad Negative tone & $-$.21 & \textbf{$-$.32} & .06 & $-$.21 & \textbf{.47} & $-$.18 & \textbf{.34} & \textbf{.49} & .213 \\
\quad Positive emotion & .14 & $-$.25 & $-$.15 & $-$.15 & $-$.03 & \textbf{.58} & .13 & .02$^\dagger$ & .157 \\
\quad Anxiety words & $-$.03 & $-$.06 & $-$.04 & $-$.04 & $-$.03 & $-$.03 & .00$^\dagger$ & \textbf{.62} & .293 \\
\quad Sadness words & $-$.04 & $-$.04 & $-$.04 & $-$.04 & $-$.02 & $-$.03 & \textbf{.32} & .00$^\dagger$ & .195 \\
\quad Anger words & $-$.04 & $-$.07 & .03 & $-$.06 & .18 & $-$.02 & .01$^\dagger$ & $-$.01$^\dagger$ & .057 \\
\quad Swear words & $-$.04 & $-$.08 & .02 & $-$.04 & .21 & $-$.04 & $-$.02 & .00$^\dagger$ & .066 \\
\textit{Self-focus and time} &  &  &  &  &  &  &  &  &  \\
\quad First person singular (\textit{I}) & .08 & \textbf{$-$.33} & $-$.21 & $-$.02$^\dagger$ & .06 & \textbf{.42} & .26 & .10 & .108 \\
\quad Negation & $-$.13 & $-$.04 & .24 & .01$^\dagger$ & .07 & $-$.20 & .02$^\dagger$ & $-$.06 & .037 \\
\quad Past focus & $-$.06 & $-$.10 & $-$.09 & .09 & .01$^\dagger$ & .12 & .17 & .03$^\dagger$ & .020 \\
\quad Future focus & .06 & .02 & .03 & $-$.08 & $-$.05 & $-$.11 & .02$^\dagger$ & .08 & .008 \\
\textit{Style} &  &  &  &  &  &  &  &  &  \\
\quad Question marks & $-$.09 & $-$.10 & $-$.05 & \textbf{.40} & .02 & $-$.10 & $-$.06 & .00$^\dagger$ & .124 \\
\midrule
\quad $n$ & 4,124 & 3,179 & 3,243 & 2,606 & 2,664 & 1,511 & 1,803 & 1,019 &  \\
\bottomrule
\end{tabular}
\par\smallskip
\parbox{\linewidth}{\footnotesize \textit{Note.} Cliff's $\delta$ compares the comments of each emotion profile with all other comments (positive: higher in the profile); $|\delta| \geq$ .28 before rounding in bold (medium or large; \cite{fiel_peres_effect_2026}). LIWC-22 scores of comments with at least 25 words ($N$ = 20,149); $n$ per profile in the last row. $^\dagger$ $q \geq .05$ after Benjamini--Hochberg correction; all other values $q < .05$.}
\end{table*}

Separation between emotion profiles was modest for all solutions from $k$ = 2 to 10 (silhouette .24--.30, vs.\ .19--.22 for column-permuted data), so the profiles are best read as regions of a continuous emotion space rather than discrete types. We retained $k$ = 8, the most stable solution with four or more profiles (bootstrap ARI = .98), after which adding profiles reduced the clustering objective. The 8-profile solution had a silhouette of .28 (column-permuted data: .21), and all profiles were stable across 20 bootstrap refits (mean Jaccard .87--.98; \cite{hennig_cluster-wise_2007}), the least stable being Frustrated disagreement (.87).

The eight emotion profiles are shown in Figure~\ref{fig:cluster-profiles}, and Table~\ref{tab:liwc-profiles} compares their LIWC-22 scores with those of all other comments (comments of at least 25 words, $N$ = 20,149). Each profile is described by its mean probability of each emotion, averaged over the two classifiers (Figure~\ref{fig:cluster-profiles}). The two classifiers assigned the same top label to 99\% of the comments in the reflective--analytical profile and 76\% in the enjoyment profile, but to only 14--44\% in the other profiles. These profiles are therefore defined partly by how the classifiers diverged: GoEmotions' approval- and disapproval-type labels, mapped to joy and anger, dominated two profiles, whereas DistilRoBERTa more often detected fear, sadness, and disgust. The lexicon-based LIWC measures converged with the classifier-based profiles where the emotion was clear, and the representative comment content shed light where they did not. We describe the profiles in three groups: evaluative stances, self-focused experience, and threat. All 15 medium or large LIWC differences (bold in Table~\ref{tab:liwc-profiles}) kept their direction, and all but one became larger, when the analysis was restricted to comments that clearly belonged to their profile (silhouette $>$ .2, 64\% of comments).

\subsubsection{Evaluative stances}
 
The four largest profiles (66\% of comments) took positions on agentic coding rather than reporting emotional reactions to it. None had elevated anxiety, sadness, or anger words (all $\delta \leq .03$); they differed from other comments in tone, self-reference, and form.
 
\textit{Pragmatic control} (19\%) combined neutral (.47) and joy (.38), but the classifiers agreed on the top label for only 14\% of its comments, the lowest of all profiles: its joy came mainly from GoEmotions' approval-type labels. Its emotional tone was more positive than that of other comments ($\delta$ = .34), but it contained no more positive-emotion words ($\delta$ = .14). The representative comments described bounded delegation of small, well-specified tasks, such as single functions, refactors, tests, and boilerplate, while the commenter retained control over architecture, complex logic, and verification. AI was framed as a coworker, intern, or sounding board, and trust in its output was conditional. The positive tone thus reflected a composed sense of competence and control rather than enthusiasm:
 
\begin{quote}
\small
``I use AI for small functions I don't feel like writing, but for complex logic I talk it through with my agent as a way of thinking aloud, and once I have the roadmap I write the code myself.'' (paraphrased, Pragmatic control)
\end{quote}
 
\textit{Reflective--analytical} comments (18\%) were predominantly neutral (.80), and the classifiers agreed on 99\% of them. They were the least self-focused (first-person singular $\delta = -.33$) and contained fewer negative-tone words than other comments ($\delta = -.32$). The representative commenters reasoned about trade-offs: cognitive offloading and the erosion of debugging and problem-solving skills, the continued need for human expertise in business logic, security, and scalability, and a balanced division of labor in which AI handles routine tasks. Even strongly critical positions were argued rather than emoted, so the neutral label reflects tone, not a lack of stance:
 
\begin{quote}
\small
``Once you are impressed by the tool, you stop debugging and rereading its code, trust it more and more, and gradually your problem-solving and troubleshooting skills erode.'' (paraphrased, Reflective--analytical)
\end{quote}
 
\textit{Frustrated disagreement} (15\%) was mostly neutral (.52) with a secondary anger component (.23), which came largely from GoEmotions' disapproval and annoyance labels (agreement 44\%). Its comments contained more negations ($\delta$ = .24) and fewer first-person pronouns ($\delta = -.21$) than other comments, and their tone was only slightly more negative ($\delta = -.17$). Representative commenters either deflated perceived hype, for example by calling LLMs fancy autocomplete, or criticized skeptics for failing to adapt. Many warned that overreliance on AI risks learning and one's own skills, even as they acknowledged substantial productivity gains. Irritation was conveyed through dismissive, corrective stance-taking rather than emotion words:
 
\begin{quote}
\small
``The real problem is that people, encouraged by AI companies' advertising, treat AI as a personal genie that can solve anything on command, when its context and common sense are limited and over-relying on it is foolish, even though I use it daily and it speeds up my programming enormously.'' (paraphrased, Frustrated disagreement)
\end{quote}
 
\textit{Skeptical questioning} (14\%) was characterized above all by question marks ($\delta$ = .40); its emotional tone did not differ from that of other comments ($\delta$ = .00). Although its dominant emotion was surprise (.43, with neutral .39; agreement 32\%), this reflected rhetorical form: representative commenters voiced skepticism through questions, ellipses, and exaggerated disbelief aimed at AI-coding hype, at claims in the videos, or at other commenters, ranging from substantive skepticism about development practices to sarcasm and personal attacks:
 
\begin{quote}
\small
``Have we already forgotten Agile's lesson that full specifications can't realistically be written before the code, or how often documentation falls out of sync with it?'' (paraphrased, Skeptical questioning)
\end{quote}

\subsubsection{Self-focused experience}
 
Two profiles were voiced in the first person and concerned the commenter's own experience of programming. They were the only profiles with clearly elevated first-person singular pronouns, and they addressed the same topic, the enjoyment of programming, with opposite valence.
 
\textit{Enjoyment of programming} (10\%) was the joy profile, on which the classifiers largely agreed (76\%). It had the most positive tone of all profiles (emotional tone $\delta$ = .56; positive tone $\delta$ = .57; positive emotion $\delta$ = .58) and the most first-person pronouns ($\delta$ = .42). The representative comments showed a tension between enjoyment regained and enjoyment displaced. Some described AI as restoring creative engagement: retired engineers returned to coding, developers recovered from burnout, and long-postponed personal projects became feasible. Others located the pleasure of programming in the act of thinking itself, which delegation removes. The two positions differed in where enjoyment lies: when it lies in what gets built, AI lowers barriers and enjoyment is regained; when it lies in reasoning through problems, AI takes over that act and enjoyment is displaced:
 
\begin{quote}
\small
``Programming is about more than getting things done. The real enjoyment comes from thinking and doing things ourselves, so as amazing as AI is, assistants should leave developers more of the thinking to keep them engaged and learning.'' (paraphrased, Enjoyment of programming)
\end{quote}
 
\textit{Erosion of craft and meaning} (8\%) was dominated by sadness (.52; agreement 38\%), with smaller joy (.11) and anger (.09) components. It was the only profile with elevated sadness words ($\delta$ = .32), together with negative tone ($\delta$ = .34), first-person pronouns ($\delta$ = .26), and past focus ($\delta$ = .17). Its overall emotional tone was only slightly negative ($\delta = -.15$), based on the representative comments, plausibly because it was named what had been lost, such as joy, fun, and magic. Representative comments described how agents had diminished the intrinsic enjoyment, ownership, and craftsmanship of programming and reduced the commenter's role to delegating and supervising. Organizational and economic pressures were said to have amplified the loss, including raised productivity expectations, clients devaluing developers' work, and concerns about replaceability. A comment described coping by returning to manual coding or restricting AI to repetitive tasks, but resignation dominated:
 
\begin{quote}
\small
``The old magic of coding is gone for good, since knowing that AI can do hours of manual work in minutes has taken away the joy.'' (paraphrased, Erosion of craft and meaning)
\end{quote}

\subsubsection{Threat}
 
The remaining two profiles were the most negative in tone, but in both the LIWC signature diverged from what the emotion label would suggest, and the representative comments elaborate on why.
 
\textit{Professional identity threat} (12\%) combined anger (.37) and disgust (.24), with the classifiers agreeing on only 24\% of its comments. It had the most negative emotional tone of all profiles ($\delta = -.37$; negative tone $\delta$ = .47), yet its anger ($\delta$ = .18) and swear words ($\delta$ = .21) were only slightly elevated. Representative commenters described being reduced from builders to perpetual reviewers of machine-generated code, linking this to lost control, lost comprehension of the codebase, and lost enjoyment, and they criticized an industry seen as driven by hype and lock-in. The negativity was also directed at people: skeptics dismissed AI output as ``slop,'' and proponents framed criticism as a ``skill issue'' or as other developers failing to adapt. Contempt and dismissal were thus expressed through evaluative words, which LIWC might count as negative tone rather than anger, and attitudes toward agentic coding appeared to mark in-group and out-group membership within the profession:
 
\begin{quote}
\small
``Coding with AI turns you from a developer into a permanent code reviewer and tester, and there's no fun left in it.'' (paraphrased, Professional identity threat)
\end{quote}
 
\textit{Threat appraisal} (4\%) was dominated by fear (.49), detected mainly by DistilRoBERTa (agreement 25\%), with a secondary joy component (.15). Anxiety words separated the profiles more than any other feature ($\eta^2_H$ = .29) and were markedly elevated only here ($\delta$ = .62), together with negative tone ($\delta$ = .49). Unlike the self-focused profiles, however, threat appraisal representative comments contained barely more first-person pronouns ($\delta$ = .10) or future-oriented words ($\delta$ = .08) than other comments. The threats were mostly not about the commenter's own career: they ranged from proximal concerns about lost oversight, code maintainability, and the standing of mid-level engineers to distal risks such as scams, democratic erosion, and weaponization. Other representative comments used the same threat vocabulary to dismiss these concerns, framing the technology as overhyped ``mimicry'' or harmless to their own work, which may partly account for the profile's joy component. Both positions revolved around human control, its erosion or its persistence:
 
\begin{quote}
\small
``People credit the technology with capabilities it doesn't really have, and letting it churn out thousands of lines of code without human direction terrifies me as the engineer who has to maintain it, so I keep control of the architecture and treat it as just a tool.'' (paraphrased, Threat appraisal)
\end{quote}

\section{Discussion and conclusion}

Critical YouTube discourse on agentic coding consisted mostly of evaluative stances rather than explicit emotional expression. Although the videos were selected for critical content, the comments ranged from approval to dismissal of critics. Where emotion was explicit, it concerned control over one's work and the value of programming, the two appraisals that control-value theory places at the source of achievement emotions \cite{pekrun_control-value_2006}. LIWC converged with the three clearest profiles (enjoyment, erosion of craft and meaning, and threat appraisal) and qualified the others. Pragmatic control expressed measured approval rather than joy. Professional identity threat conveyed contempt through evaluative words rather than anger words. Skeptical questioning was defined by its rhetorical form rather than by surprise. Depending on the classifier, joy was assigned to 9\% or 32\% of the comments. This extends evidence of tool disagreement on software engineering text \cite{jongeling_negative_2017,novielli_assessment_2021,jung_engineers_2022} from polarity to discrete emotions. It also cautions against single-tool polarity analyses of learners' discourse \cite[e.g.,][]{zhu_sentiments_2025}: AIED research that infers affect from text should triangulate across tools and content.

Pragmatic control retained architecture and verification and was positive in tone. Professional identity threat described being reduced to a permanent reviewer and was the most negative profile. The supervisory work identified in developer studies \cite{vella_impact_2026}, together with the loss of comprehension, control, and ownership \cite{chen_code_2026,pu_assistance_2025}, is thus experienced as a loss, not merely a change in tasks. Threat appraisal converged on control from both sides: fearful comments stressed its erosion, and dismissive comments, reflecting low-threat or high-control appraisals, stressed its persistence.

The enjoyment and erosion profiles discussed the same topic with opposite valence. When the value of programming lies in what gets built, agents lower barriers and regain enjoyment. When the value lies in reasoning through problems, agents take over that act, and enjoyment is displaced. This reconciles the mixed affective evidence: AI can relieve frustration and increase enjoyment \cite{bassner_less_2026,fan_impact_2025,butler_dear_2025} while also adding stress \cite{meem_investigating_2025}, and developers can hold positive and negative affect at once \cite{altork_motivation_2026}. In each case, the outcome depends on where the value of programming is located.

The findings also bear on the distinction between experience and anticipation. Sadness was first-person and past-focused, consistent with losses already experienced. Fear was not more self-focused than other comments and mostly concerned society and software quality. Surveys and imagined scenarios have elicited fear of replacement and career uncertainty \cite{kuhail_will_2024,melegati_exploring_2024,al-nasah_artificial_2026}. In unprompted discourse, however, commenters more often grieved present changes in ownership and meaning than feared for their own jobs.

Because the data are public discourse rather than learning data, the following are implications to test in educational settings. First, representative commenters described the performance--learning dissociation found in controlled studies \cite{bassner_less_2026,chakraborty_effect_2026,balepur_impaired_2026}, suggesting it carries over from assistants to agents. Second, pragmatic control offers a model of competent agent use: bounded delegation with retained verification. Specification, verification, and calibrating an agent's autonomy \cite[e.g.,][]{shukla_hedwig_2026} could be taught explicitly, with incremental rather than whole-task delegation \cite{kumar_why_2025}. Third, because confusion and frustration are part of learning to program \cite{bosch_affective_2017}, agents designed for learning may need to preserve productive struggle \cite[e.g.,][]{tran_why_2026}, for example by withholding complete solutions, fading support, or prompting learners to explain and verify agent output. Finally, attitudes toward agents marked in-group and out-group positions within the profession, so courses could treat agentic coding and its implications for learners' emerging professional identity as a subject of critical reflection rather than presenting its adoption as a given.

The study has limitations. The videos were purposively sampled for critical content, so the profiles show the range of selected affect, not its prevalence. Commenters were anonymous and self-selected, and whether they were professional developers, students, or other viewers could not be verified; the findings describe this discourse, not programmers as a population. As noted, classifier agreement indicates consistency, not accuracy; human annotation of a stratified sample is a necessary next step, particularly for sarcasm and programming terminology. LIWC covered only comments of at least 25 words, and only a set of representative comments per profile was analyzed qualitatively. Future work should extend the qualitative analysis to larger samples of comments and examine these profiles among learners in agentic-coding courses, alongside self-reports and learning outcomes.

In conclusion, critical discourse on coding agents in this sample was mostly evaluative, and when it expressed emotion, it focused on control over one's work and the value of programming. Agents restored enjoyment for those who valued what they built and eroded it for those who valued reasoning itself. For AIED, text-based affect detection should be validated across tools, delegating to and verifying agents could be taught as skills, and agents for learning should leave learners in control of the reasoning that makes programming worth learning.

\begin{acks}
This work was supported by the Research Council of Finland (grant numbers 353325, 377018, 377020) and Business Finland (grant numbers 2512/31/2025, 1126/31/2025).
\end{acks}

\section*{Declaration of Generative AI and AI-assisted technologies in the writing process}

During the preparation of this work, the author(s) used Grammarly and Claude Opus 5.5 to proofread and suggest improvements to the manuscript's readability and grammatical clarity. After using this tool/service, the author(s) reviewed and edited the content as needed and take(s) full responsibility for the content of the publication.

\printbibliography



\end{document}